\documentclass[aps,prb,a4paper,groupedaddress, amsfonts, amssymb, amsmath,twocolumn,10pt,showkeys]{revtex4-2}

\usepackage{amsmath,amssymb}
\usepackage{iftex}

\usepackage[T1]{fontenc}
\usepackage[utf8]{inputenc}
\usepackage{textcomp}

\usepackage[english]{babel}

\usepackage{hyperref}
\usepackage{graphicx}
\usepackage{color}
\usepackage{ulem}

\usepackage{lmodern}
\usepackage{graphicx}

\begin{document}

\title{Emergent domain wall induced electron states on the surface of
easy-plane magnetic materials with strong spin-orbit coupling}

\author{V. N. Men'shov (ORCID: 0000-0003-3566-6227)}
\email{vnmenshov@mail.ru}
\author{ I. P. Rusinov (ORCID: 0000-0002-6166-2580)}
\email{rusinovip@gmail.com}
\affiliation{Lebedev Physical Institute of the Russian Academy of Sciences, 119991, Moscow, Russia}
\affiliation{St. Petersburg State University, 199034  St. Petersburg, Russia}

\author{E. V. Chulkov (ORCID: 0000-0002-3957-3178)}
\affiliation{St. Petersburg State University, 199034  St. Petersburg, Russia}
\affiliation{Donostia International Physics Center (DIPC), Paseo Manuel de Lardizabal 4, 20018 Donostia/San Sebastián, Basque Country, Spain}

\date{\today}

\begin{abstract}
Despite increasing interest in the discovery of new magnetic materials
with the nontrivial band structure and their intensive investigations,
the origin of the robust electron states caused by magnetic domain walls
(DWs) and their features remain poorly understood. This article is aimed
at studying how electron scattering on DWs modifies the surface
electronic structure of an easy-plane magnetic materials with a strong
Bychkov-Rashba effect. It is shown that a smooth boundary between
domains with the opposite direction of magnetization lying in the
surface plane can induce one-dimensional electronic states of four
different types: a resonant state possessing a flattened band between
the band-crossing points and a pair of linearly dispersing states are
always present; particle- and hole-like resonant states with parabolic
dispersion occur on a relatively wide magnetic wall; in addition, a
bound state is split off from the continuum of two-dimensional states.
We discuss the conditions for such states to occur, their spectral,
spin-polarization and spatial characteristics as a function of the
DW width and possible physical consequences. In particular, our
study reveals that an increased robustness in the flattened band
resonant states correlates with the DW width increase. Such states
arising on the surface with a multi-domain texture are shown to manifest
in a drastic enhancement of spin susceptibility in out-of-plane external
magnetic field.    
\end{abstract}


\maketitle

\section{INTRDUCTION}

Electron states induced by sample boundaries are studied in a wide range
of systems, including both materials with topological peculiarities of
the three-dimensional (3D) band structure and heterostructures on their
basis~\cite{RevModPhys.82.3045,RevModPhys.83.1057,Tokura2019}, because their existence may significantly modify
physical properties of these systems. Diluted ferromagnetic topological
insulators (TIs) realized by doping Cr or V into
(Bi$_x$Sb$_{1-x}$)$_2$Te$_3$~\cite{10.1126/science.1234414}
and intrinsic antiferromagnetic (AFM) TIs
MnBi$_2$Te$_4$ where magnetic atoms occupy
definite crystallographic positions~\cite{Otrokov2019} have been shown to possess
intriguing phenomena such as quantum anomalous Hall effect~\cite{RevModPhys.95.011002} and
axion insulator phase~\cite{10.1063.5.0038804} due to the presence of low-dimensional
robust electron states with spin-momentum locking at surfaces/interfaces
and edges of the thin film samples~\cite{Zhao2023}. For this reason,
understanding the factors that drive the formation and characteristics
of topologically protected electron states is of the utmost importance
for developing low-dissipation, multifunctional spintronic applications.

In recent years, significant efforts have been made to expand the field
of novel quantum materials, encompassing various platforms in which
intrinsic magnetic order is intertwined with non-trivial electron
properties. The density functional theory 
calculations~\cite{PhysRevB.103.235142} have
predicted the in-plane sublattice magnetization in the vanadium-based
family of AFM TIs
V(Bi,Sb)$_2$(Se,Te)$_4$, which
could diversify the collection of exotic fermion states at the TI
surfaces and in thin films~\cite{PhysRevB.83.245428}. 
Of particular interest is the
family of layered Eu-based EuA$_2$X$_2$ (A =
Zn, Cd, In, Sn; X = P, As, Sb, Bi) compounds, see the review 
article~\cite{Chen2025} 
and the ones linked within it. Nearly all representatives of
the family exhibit an A-type AFM order between ferromagnetic planes with
in-plane polarization of Eu moments in the ground state, in contrast to
MnBi$_2$Te$_4$ and related materials. Some of
them are considered as candidate axion insulators, for instance,
EuIn$_2$As$_2$ and
EuSn$_2$As$_2$. Others, such as
EuCd$_2$As$_2$, EuZn$_2$As$_2$ and EuCd$_2$Sb$_2$ have been proposed 
to be Weyl semimetals. However, recent findings have indicated 
that high-quality EuCd$_2$As$_2$, EuZn$_2$As$_2$ and
EuCd$_2$Sb$_2$ crystals are rather
topologically trivial antiferromagnetic semiconductors~\cite{Chen2025}. 
Many
members of the EuTX family (T=Cu, Ag, Au), including EuAgAs and EuAuAs,
are also recognized as layer antiferromagnets with easy-plane anisotropy
hosting topologically nontrivial 3D band 
structure~\cite{PhysRevB.103.L241112, PhysRevB.109.155152, PhysRevB.105.045103}.

Despite the advances in investigations of bulk electronic and magnetic
properties of the EuA$_2$X$_2$ and EuTX
materials, their surface properties have received considerably less
attention. Especially, the surface electron states remain underexplored
so far. At the surface of the compounds containing heavy elements in the
A or X or T sublattices, the Bychkov-Rashba (BR) 
effect~\cite{Bychkov_1984, Bychkov_1984-2}
arises due to breaking of the inversion symmetry and strong spin-orbit
coupling (SOC). Therefore, it should be expected that, regardless of the
specifics of the 3D band structure of the
EuA$_2$X$_2$ and EuTX materials, the BR
momentum-dependent spin splitting together with (the) exchange splitting
will lead to significant modification of the surface band structure~\cite{Bihlmayer_2015, Manchon2015}. 
Furthermore, the crystal structure of the
EuA$_2$X$_2$ and EuTX compounds with the
triangular Eu layers in the basic plane implies the formation of
magnetic domains having different polarization of the Eu local moments
according to the C$_3$ symmetry. Domain textures with
spatially varying magnetization have been observed in
EuCd$_2$As$_2$~\cite{PhysRevB.97.214422},
EuCd$_2$Sb$_2$~\cite{PhysRevB.98.064419},
EuZn$_2$Sb$_2$~\cite{PhysRevB.109.125107},
EuSn$_2$(As,P)$_2$~\cite{Saatjian2025}.

The significant spin splitting associated with structure inversion asymmetry in combination with the in-plane ferromagnetically ordered 4f-moments in the near-surface Eu or Gd layers was observed at the Si surface of the EuIr$_2$Si$_2$ and GdIr$_2$Si$_2$ compounds in Refs.~\cite{Schulz2019, PhysRevB.103.035123}.

It is believed that surface electronic states may be localized at
magnetic domain boundaries, which are naturally present in the material
samples. The DW-induced states can strongly affect the transport and
magneto-transport properties of the above-mentioned compounds.

Electronic states on magnetic DWs in TI have been studied theoretically
in Refs.~\cite{PhysRevB.101.155420, 
PhysRevB.86.035151, 
PhysRevB.102.125409, Wakatsuki2015, PhysRevB.94.020411, 
PhysRevB.92.085416, JETPL.117.147, Menshov2019, PhysRevB.106.205301,
PhysRevB.104.035411, Menshov2021, PhysRevB.99.115301, 
PhysRevB.110.195405, Menshov2025}. 
Note that in these papers, as a rule, the DWs
were modeled as rigid boundaries between domains with opposite
polarization and the analysis was carried out in a linear approximation
in momentum. We previously have considered the problem of
one-dimensional (1D) electron states emerging at magnetic DWs on the
surface with strong BR 
effect~\cite{PhysRevB.110.195405, Menshov2025, Menshov_2025_SSP}. 
A single magnetic DW on such
a surface was predicted to host a robust 1D resonant state which bears
the basic properties similar to those of the 1D topologically protected
state at DW on the magnetic TI surface. It should be noted that in
theoretical studies DWs with collinear out-of-plane texture of
magnetization have been most often considered. Situations with in-plane
or non-collinear textures have received much less attention.

In this connection a question arises as to how the factor of a finite
width of DW affects the surface fermions with quasi-relativistic
spectrum in the case of a material with easy-plane magnetic anisotropy.
To address this issue, we develop the previous 
approach~\cite{PhysRevB.110.195405} and
explore the electron structure modification under the exchange field of
a smooth in-plane magnetization texture on surface with the
strong BR spin splitting. In the present study, we unveil that the
sign flip of the magnetization across the single DW harbors not only 1D
spin-polarized state with almost flat band but also a pair of states
with a linear spectrum. Moreover, gapped states like Volkov-Pankratov
(VP) ones emerge if the DW is sufficiently broad. All three types of
these states are resonant and are treated on the same footing. Below,
their main spectral and spatial characteristics are described.
Importantly, we demonstrate that, as the width of the boundary between
domains increases, the flattened band state becomes more robust. We
discuss how the states induced by DW could be detected experimentally.
While DWs are inevitable ingredients for almost any magnetic material,
their role, as shown below, may be critical for spin response of the
surface with the strong BR splitting to the out-of-plane magnetic field.

\section{DOMAIN WALL INDUCED SURFACE STATES}

We theoretically explore electrons that are subject to the momentum-dependent BR spin splitting at the surface of a 3D semiconductor~\cite{Bychkov_1984, Bychkov_1984-2}.
In addition, these electrons
experience an exchange field which is
caused by local magnetic moments randomly diluted or regularly arranged
in the semiconductor host. Our analysis is based on the minimal model of
such electrons moving along the surface parallel to the
$(x,y)$ plane, which is described by the 2D 
Hamiltonian in the spin basis~\cite{Bihlmayer_2015, Manchon2015, Bihlmayer2022}:

\begin{equation}
H(\mathbf{k}) = \frac{k^2}{2m^*} \sigma_0 - 
\alpha ([\mathbf{k} \times \boldsymbol{\sigma}] \cdot \mathbf{e}_z) + 
(\boldsymbol{\Delta} \cdot \boldsymbol{\sigma}),
\label{eq:one}
\end{equation}
where $\mathbf{k} = (k_x, k_y)$ is the momentum, 
$\boldsymbol{\sigma} = (\sigma_x, \sigma_y, \sigma_z)$ is the Pauli matrix vector, 
and $\sigma_0$ is a unit $2 \times 2$ matrix. The first term, 
expanded to quadratic order in $k$ around the $\bar{\Gamma}$ point 
(the 2D Brillouin zone center), represents the kinetic energy of 
electron with an effective mass $m^*$. For certainty, we consider 
2D states formed near the bottom of the 3D conduction band of the 
semiconductor. We set $\hbar = 1$ everywhere. 
In the vector product term, $\alpha$ is the SOC parameter, and $\mathbf{e}_z$ 
is the direction of the BR field orthogonal to the surface. 
The last term takes into account the coupling of electron spin with 
an exchange field $\boldsymbol{\Delta} = J\boldsymbol{M}$ arising from 
magnetic order with a 
surface magnetization $\boldsymbol{M}$, where $J$ is an exchange integral. 
Since we use the envelope wave function approximation, 
it is implied that averaging over short-wavelength fluctuations of 
charge and spin density has already been carried out. As a consequence, 
the parameter $\alpha$ is supposed to be uniform in the $(x, y)$ plane, 
while the exchange field, $\boldsymbol{\Delta}(x, y)$, can vary on a scale 
exceeding the distance between magnetic atoms.

\begin{figure}[t]
    \centering
    \includegraphics[width=\linewidth]{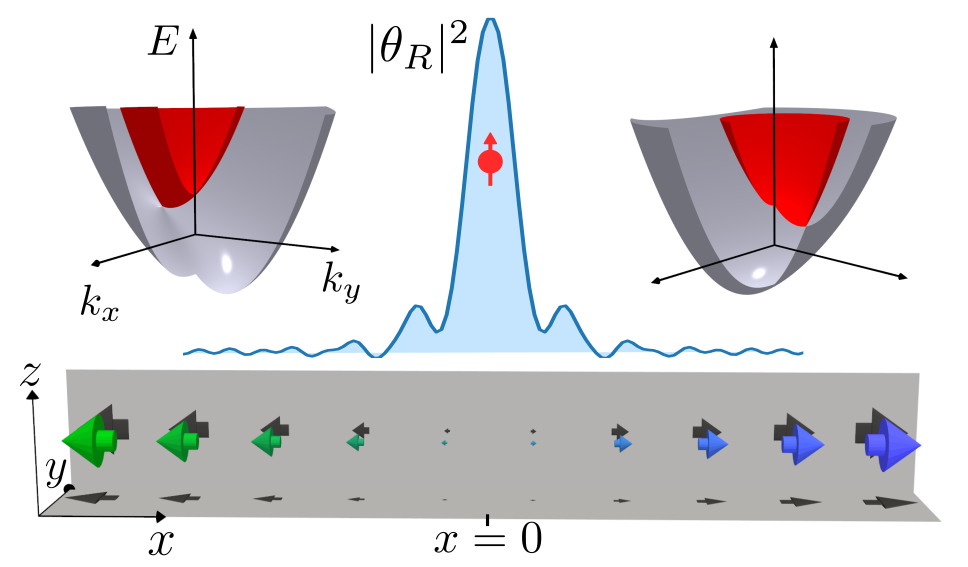}
    \caption{
Schematic illustration of the 1D resonant state appearing at magnetic DW on the surface with the strong SOC. The figure highlights the general features of the system under consideration. The blue and green arrows symbolically indicate real-space variation of the amplitude and sign of the in-plane exchange field
$\boldsymbol{\Delta}(x)=\boldsymbol{e}_x \Delta(x)$ near the DW. The spectrum of the 2D electron gas under BR-splitting, $E^{\pm}_{r,l}(k_x,k_y)$, is represented for the right and left magnetic domains, where $\Delta(x\to\infty)\to\Delta_0$ and $\Delta(x\to-\infty)\to-\Delta_0$, respectively. The probability density
$|\theta_R^{\sigma}(x)|^2$ for the flattened band resonant state
$\varepsilon_R^\sigma(k_y)$ hosted by DW is depicted in blue, while the red arrow marks the direction of the state spin polarization.
}
\label{fig:Fig0}
\end{figure}

\begin{figure*}[t]
    \centering
    \includegraphics[width=0.8\textwidth]{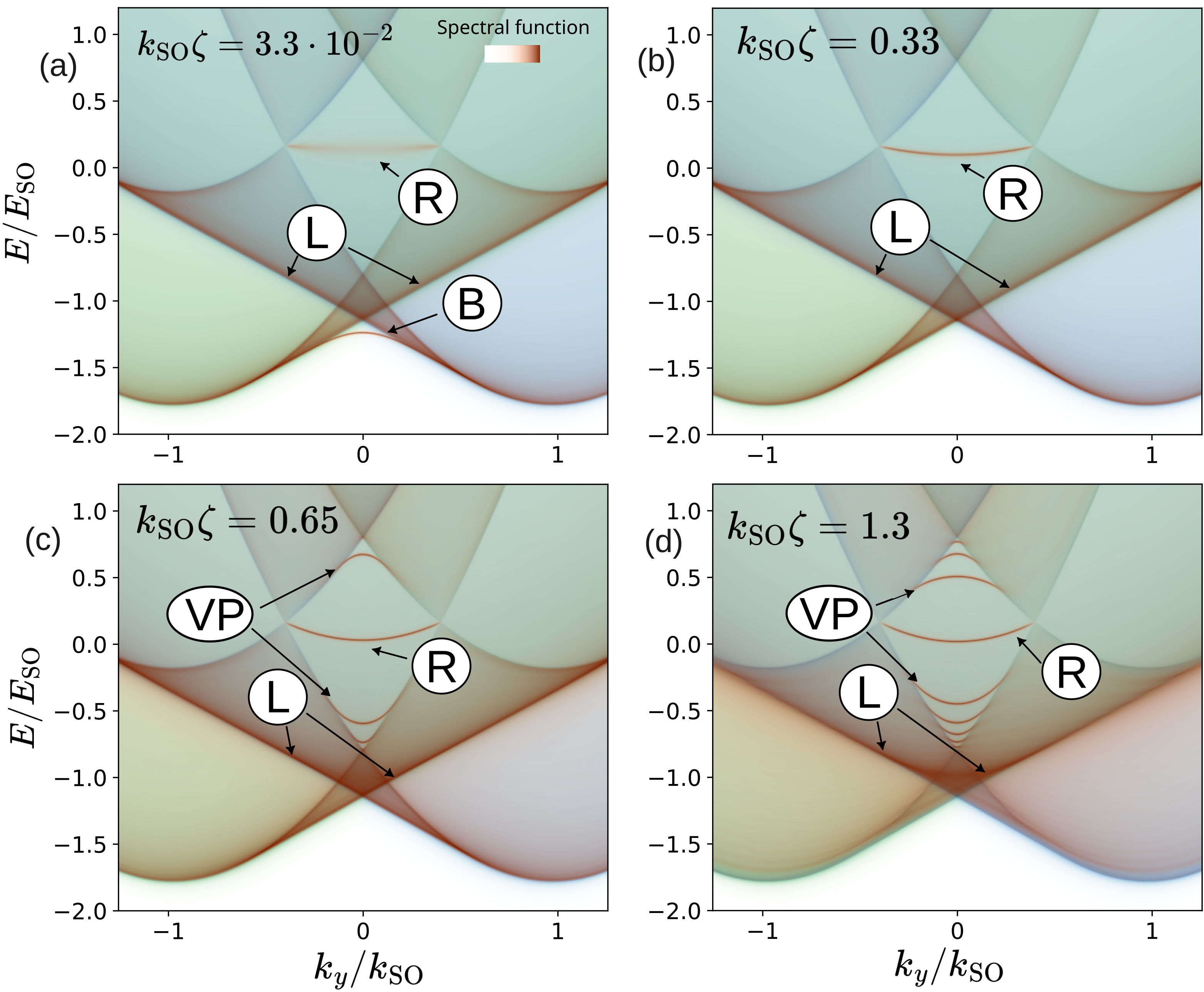}
    \caption{
Evolution of spectral characteristics of electronic states on the
surface with the BR-splitting divided into two in-plane magnetic domains
as the DW width $\zeta$ increases. The
distribution of the corresponding exchange field has the form
$\Delta(x)=\Delta_0\tanh(x/\zeta)$. The ratio of the exchange energy to
the BR-splitting energy is given by $\Delta_0/E_\text{SO} = 0.75$.
The four panels (a), (b), (c), (d)
correspond to the key moments of the variation of the 1D states
dispersion, which are designated by the dimensionless value
$k_\text{SO}\zeta$. The spectral functions of the
DW-induced 1D states are represented by thin cherry-colored lines
against the background of the spectral function projection of the 2D
states in magnetic domains, $E^{(\pm)}_{r,l}(k_x,k_y)$. The
symbols R, VP, L and B denote, respectively, the flattened band resonant
state, $\varepsilon^{\sigma}_R(k_y)$, the VP resonant states,
$\varepsilon^{(n)}_\text{VP}(k_y)$, the linearly dispersing states
$\varepsilon^{\sigma}_L(k_y)$, and the bound state,
$\varepsilon_B(k_y)$.}
\label{fig:Fig1}
\end{figure*}

With the in-plane exchange field, the rotation symmetry around the axis 
$\mathbf{e}_z$ of the system is lost. Here we discuss a single DW with a smooth 
kink-like profile $\boldsymbol{\Delta}(x, y) = \mathbf{e}_x \Delta(x)$, 
which vanishes at the 
inter-domain boundary $x = 0$ and gets closer to 
$\Delta(x \to \pm\infty) \rightarrow \pm\Delta_0$ far away from it, as shown schematically in Fig.~\ref{fig:Fig0}. 
The spectrum of the 2D states of the Hamiltonian~(\ref{eq:one}) is described by the 
four branches $E_{r,l}^{(\pm)}(k_x, k_y)$, where
$E_{r}^{(\pm)}(k_x, k_y) = \frac{k^2}{2m^*} \pm \alpha \sqrt{k_x^2 + (k_y + k_0)^2}$
is for the right domain at $x > 0$ and
$E_{l}^{(\pm)}(k_x, k_y) = \frac{k^2}{2m^*} \pm \alpha \sqrt{k_x^2 + (k_y - k_0)^2}$
is for the left domain at $x < 0$; $k_0 = \frac{\Delta_0}{\alpha}$, 
$k = \sqrt{k_x^2+k_y^2}$.
The spin-dependent energy dispersion relations $E^{(\pm)}_{r,l}(k_x,k_y)$ as functions of momentum are quasi-parabolic, and their minima are shifted to the left and right from the
$\overline{\Gamma}$ point by an amount $k_\text{SO}$ along $k_y$, as can be seen in Figs.~\ref{fig:Fig0} and ~\ref{fig:Fig1}.
In the case of $\Delta_0=0$, the spectra $E^{(\pm)}_{r,l}(k_x,k_y)$
reduce to $E^{(\pm)}(k_x,k_y) = \frac{k^2}{2m^{*}} \pm \alpha k$
on both sides of the DW. Even in the absence of a magnetic order, the BR SOC lifts out the spin degeneracy of the 2D states except for $\mathbf{k}=0$ and locks the spin orientation perpendicular to the momentum in such a way that $(\langle \boldsymbol{\sigma} \rangle \cdot \boldsymbol{k})=0$ for both the upper $E^{(+)}(k_x,k_y)$ and lower $E^{(-)}(k_x,k_y)$ chiral (spin-helical) branches.
For the in-plane magnetization, the 2D 
surface states remain gapless, and the Kramers degeneration nodes are 
simply displaced in momentum space from 
$\mathbf{k} = 0$ to $\mathbf{k} = (0, \pm k_0)$. Except for such a shift, 
the surface states do not respond to a uniform in-plane exchange field 
due to the spin-momentum locking~\cite{PhysRevB.93.214502}. 
However, as we will see below, 
the magnetization texture in the DW form significantly modifies the 
surface electron structure.

To learn the role of magnetic DW texture in the surface state modification, 
we need to solve the 1D equation 
$H(x, k_y) \theta(x, k_y) = 
\varepsilon(k_y) \theta(x, k_y)$,
where the spinor envelope function $\theta(x, k_y)$ and 
energy $\varepsilon(k_y)$ depend on the momentum
$k_y$ that is preserved because the system maintains uniformity in 
the $\mathbf{e}_y$ direction. In general, this is a
difficult task. However, by omitting the kinetic energy term, we reduce the 
Hamiltonian~(\ref{eq:one}) to one obeying chiral 
symmetry~\cite{RevModPhys.88.035005}, which presupposes the
existence of a flat-band edge state in the vicinity of an isolated node~\cite{PhysRevLett.119.266402}. 
Indeed, by directly solving the wave equation, one obtains a solution with 
zero energy, $\varepsilon^{(0)}(k_y) = 0$, i.e., the bound state 
with a flat band existing within the interval between
the nodes, $|k_y| < k_0$~\cite{PhysRevB.103.235142, PhysRevB.104.035411}. 
The corresponding envelope 
function localized on the DW can be written in the following form:
$\theta^{(0)}(x) = 
\theta_0 
\begin{pmatrix}
1 \\
0
\end{pmatrix}
\exp \left[ \int_{0}^{x} (k_y - \frac{\Delta(\xi)}{\alpha}) d\xi \right]$,
where $\theta_0$ is a normalization constant that depends on 
$\Delta(x)$. Furthermore, such a dispersionless state is 
fully spin polarized normal to the surface, i.e., the spin expectation 
values read $\langle \sigma_z \rangle \neq 0$ and 
$\langle \sigma_x \rangle = \langle \sigma_y \rangle = 0$,
where $\langle \sigma_i \rangle = \langle \theta | \sigma_i | \theta \rangle$. 
Thus, the spectrum and spin polarization of the DW-state do not depend on 
the specific distribution of the exchange field, but are determined only by 
the asymptotic constraint.

As demonstrated in Refs.~\cite{PhysRevLett.119.266402, PhysRevB.98.161111},
upon breaking chiral symmetry, the edge-state band
departs from $\varepsilon(k_y) = 0$,
but continues to persist as long as the linear-in-momentum
part of the model is dominant. The Hamiltonian~(\ref{eq:one}) does not respect exact chiral
symmetry due to the presence of the kinetic energy term, which leads to a certain
modification of the DW-induced state $\varepsilon^{(0)}(k_y)$ described above. Near the $\overline{\Gamma}$ point, where the quadratic in momentum term is relatively small, this 
problem was solved
for the low-energy state $\varepsilon^{(0)}(k_y)$ in~\cite{PhysRevB.110.195405}. It has been shown that, on the surface of a
magnetic semiconductor with a strong BR effect, an electron scattering at an
extremely sharp antiphase boundary, 
$\boldsymbol{\Delta}(x,y) = \mathbf{e}_x \Delta_0 \text{sgn}(x)$, 
leads to the appearance of
a 1D resonant state within the rhombus-like momentum-energy window framed by
the projections of four 2D branches $E_{r,l}^{(\pm)}(k_x = 0, k_y)$. In the leading 
order of
perturbative expansion in powers of the small parameter $\frac{\Delta_0}{4E_\text{SO}}$ 
(where $E_{SO} = m^* \alpha^2 / 2$ is
the BR splitting energy), the dispersion relation for this state can be written down
explicitly:
\begin{equation}
\epsilon_R^{(\sigma)}(k_y) = 
\lambda (k_y^2 - k_0^2) + \omega_R^{(0)} - i\Gamma_R^{(0)},
\label{eq:two}
\end{equation}
where
$$\lambda \approx \frac{2}{m^*} \left( \frac{\Delta_0}{E_\text{SO}} \right)^2, \quad
\omega_R^{(0)} = \frac{\Delta_0^2}{4E_\text{SO}}, \quad \Gamma_R^{(0)} =
\frac{\Delta_0^3}{8E_\text{SO}^2}.$$
The resonant state realm is restricted
by a small portion of the Brillouin zone, $|k_y| < k_0 \ll \frac{\pi}{a}$, 
where $a$ is a lattice constant.
The parameters $\lambda$, $\omega_R^{(0)}$ and $\Gamma_R^{(0)}$ specify 
the deviation of the DW-induced state
spectrum $\varepsilon_R^{\sigma}(k_y)$ in the model~(\ref{eq:one}) from its 
chiral-symmetric form $\varepsilon^{(0)}(k_y) = 0$. It is
characteristic that the flattened band width, $\sim\frac{\Delta_0^4}{E_{\text{SO}}^3}$, 
is narrower than the resonance
broadening $\Gamma_R^{(0)}$. The resonant state is quasi-bounded. Its envelope function,
$\theta_R^{\sigma}(x,k_y) = \theta^{(0)}(x,k_y) + \vartheta(x,k_y)$, in addition 
to the core component localized near the
DW, $\theta^{(0)}(x,k_y) \sim \exp(-k_0|x| \pm k_y x)$, acquires an oscillating 
plane-wave component for
which an estimate $\vartheta(x,k_y = 0) \sim \vartheta_{\pm} \exp(\pm 2ik_\text{SO}x)$
($k_\text{SO} = \alpha m^*$) is valid under the
condition $4E_{SO} \gg \Delta_0$. The spectral broadening, 
$\Gamma_R^{(0)} \ll \Delta_0$, and the low-amplitude
envelope correction, $|\vartheta_{\pm}| \ll |\theta_0|$, are a consequence of the 
overlap of 1D state $\epsilon_R^{(\sigma)}(k_y)$
with the branches of the 2D states $E_{r,l}^{(\pm)}(k_x, k_y)$. 
The superscript $\sigma = \uparrow, \downarrow$ indicates that
the resonant state $\varepsilon_R^{\sigma}(k_y)$ is spin-polarized either along the 
axis $\mathbf{e}_z$ or in opposite direction, depending on the sign of the exchange 
field gradient, $\frac{d\Delta}{dx}$. This polarization is significant, but not 
complete, because $\left\langle \sigma_x \right\rangle \neq 0$ and 
$\left|\frac{\left\langle \sigma_x \right\rangle}{\left\langle \sigma_z \right\rangle}\right| 
\sim \frac{\Delta_0}{E_\text{SO}}$. 
On the other hand, as the ratio $\frac{\Delta_0}{4E_\text{SO}}$ increases, 
the spectral branch of the resonant state 
$\varepsilon_R^{\sigma}(k_y)$ becomes more blurred and less spin-polarized, and its 
envelope function $\theta_R^{\sigma}(x,k_y)$ is being delocalized. 
Finally, when $4E_\text{SO} \ll \Delta_0$, the chiral symmetry of the system is 
profoundly broken and, accordingly, the signs of the 1D resonant state in real and
momentum spaces disappear~\cite{PhysRevB.110.195405}.

The in-plane DW $\boldsymbol{\Delta}(x,y) = \mathbf{e}_x \Delta_0 \text{sgn}(x)$ 
also hosts pair of 
1D resonant states with linear dispersion 
$\varepsilon_L^{(\pm)}(k_y)  = \pm v_L k_y - \omega_L - i\Gamma_L$, 
where $v_L = \frac{k_0}{m^*}$ and $\omega_L = E_\text{SO} + \omega_R^{(0)}$. 
One of these states, $\varepsilon_L^{(+)}(k_y)$, exists in the finite interval 
$ k_0 - k_\text{SO} < k_y < k_\text{SO} + k_0$, running between the 2D branches of the
right domain. The other, 
$\varepsilon_L^{(-)}(k_y)$, exists in the finite interval 
$-k_0 - k_\text{SO} < k_y < k_\text{SO} - k_0 $, running between the 2D branches of 
the left domain. The lines $\pm v_L k_y - \omega_L$ 
are tangential to the corresponding
parabolas at the endpoints of the intervals. 
The states $\varepsilon_L^{(\pm)}(k_y)$ have a trivial character and their origin is 
related to an absence of charge-conjugation symmetry in the model~(\ref{eq:one}). 
The similar states were earlier noted to arise on edge of 2D 
TI~\cite{PhysRevB.98.161111} and on a hard DW 
at the surface or in thin film of 3D topological 
insulator~\cite{JETPL.117.147, Menshov2021}. 
Such a situation was interpreted as the paradoxical presence of trivial states of 
fermions~\cite{PhysRevB.98.161111}. Besides that, the in-plane DW hosts a bound state $\varepsilon_B(k_y)$
exponentially localized about the interface. It has a parabolic-like spectrum with a 
negative effective mass below the energy level $-\omega_L$.

\begin{figure*}
    \centering
    \includegraphics[width=0.8\textwidth]{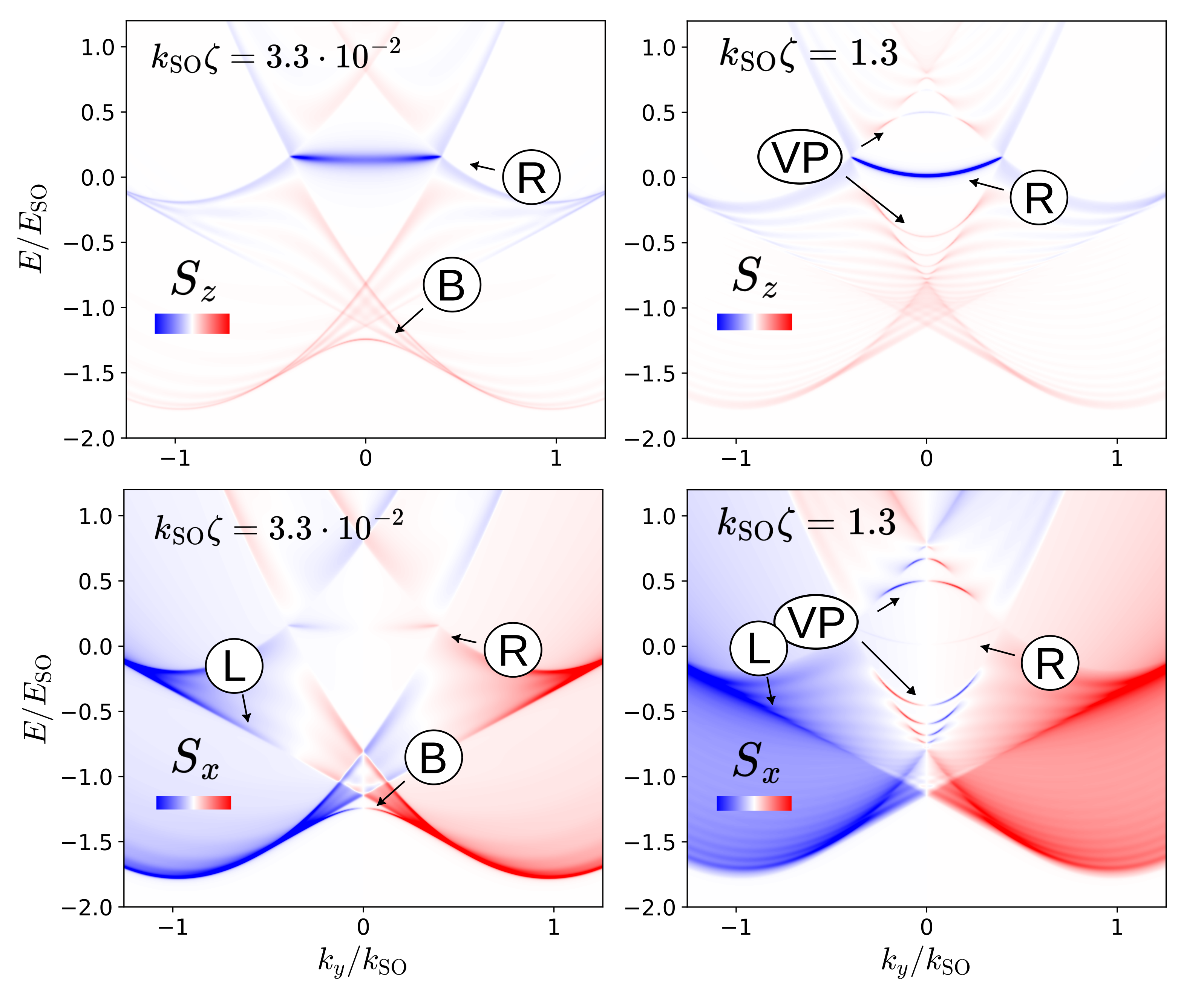}
    \caption{
Spin-resolved spectral characteristics of electronic states on the
surface with the BR-splitting divided into two in-plane magnetic domains
for two distinct values of $k_\text{SO}\zeta$. The
distribution of the corresponding exchange field has the form
$\Delta(x)=\Delta_0\tanh{(x/\zeta)}$. The ratio of the exchange energy to
the BR-splitting energy is given by
$\frac{\Delta_0}{E_\text{SO}}=0.75$. The in-plane,
$S_x$, and out-of-plane,
$S_z$, components of spin polarization of
the 2D states in magnetic domains, $E^{(\pm)}_{r,l}(k_x,k_y)$,
and DW-induced 1D states are represented by red/blue-colored lines for
positive/negative direction. The symbols R, VP, L and B denote,
respectively, the flattened band resonant state,
$\varepsilon^{\sigma}_R(k_y)$, the VP resonant states,
$\varepsilon^{(n)}_\text{VP}(k_y)$, the linearly dispersing states
$\varepsilon^{\sigma}_L(k_y)$, and the bound state,
$\varepsilon_B(k_y)$.}
\label{fig:Fig2}
\end{figure*}

To clarify the evolution of 1D states arising on finite-width DW, we resort to 
numerical analysis within the framework of the tight binding method, performing 
lattice regularization of the Hamiltonian~(\ref{eq:one}). Without losing the generality, 
the spatial distribution of the exchange field is specified by the function
$\Delta(x) = \Delta_0 \tanh(x / \zeta)$,
where $\zeta$ is a DW width. By applying periodic boundary conditions, 
we calculated a 
single-particle spectral function. This procedure is described in more 
detail in~\cite{PhysRevB.110.195405}.
The results of calculations in a situation of a relatively weak exchange field
$\frac{\Delta_0}{E_\text{SO}} = 0.75$
are shown in Fig.~\ref{fig:Fig1}. 
Here we use the dimensionless quantity $k_\text{SO}\zeta$ as the ratio between the DW
width and the SOC length scale $\sim (k_\text{SO})^{-1}$.
Four qualitatively different cases of the 
spectral image of 
the surface states are identified as follows: (a) extremely rigid DW, when
$k_\text{SO} \zeta \ll 1$;
(b) moderately rigid DW, when
$k_\text{SO} \zeta < 1$;
(c) DW of intermediate thickness,
$k_\text{SO} \zeta \sim 1$;
(d) broad DW,
$k_\text{SO} \zeta > 1$.
It is easy to distinguish the projections of the 2D surface states caused by the 
domains from the 1D states induced by the domain wall. The most interesting is the 
behavior of the resonant state with the weakly dispersive flattened band. In the 
rigid DW case, the broadening
$\Gamma_R^{(0)}$
exceeds remarkably the width of the 1D branch
$\varepsilon_R^{\sigma}(k_y)$,
which is well described by Eq.~(\ref{eq:two}). 
Substantially, as seen in Fig.~\ref{fig:Fig1}, as the DW gets wider, 
the blurring of the band
$\varepsilon_R^{\sigma}(k_y)$
decreases and its effective mass
$m_R$
reduces, although, the ratio
$m_R \gg m^*$
remains, but while the level
$\varepsilon_R^{\sigma}(0)$
shifts to larger binding energy to take a position
$\varepsilon_R^{\sigma}(0) = 0$
at
$k_\text{SO}\zeta \to \infty$.
In addition, to clarify how the DW expansion influences the spin polarization of 
the states,
$S_i(k_y) = 
\frac{1}{2} 
\frac{\langle \theta | \sigma_i | \theta \rangle}{\langle \theta | \theta \rangle}$,
we present spin-resolved spectral function in Fig.~\ref{fig:Fig2}. 
It worth to notice that, when the parameter
$k_{SO}\zeta$
increases, the spin polarization of the resonant state
$\varepsilon_R^{\sigma}(k_y)$
along the
$\mathbf{e}_z$
axis (orthogonal to both the DW direction and the orientation of the magnetization in 
the domains) enhances and, correspondingly, the spin polarization along the
$\mathbf{e}_x$
axis weakens.

\begin{figure}
    \centering
    \includegraphics[width=\linewidth]{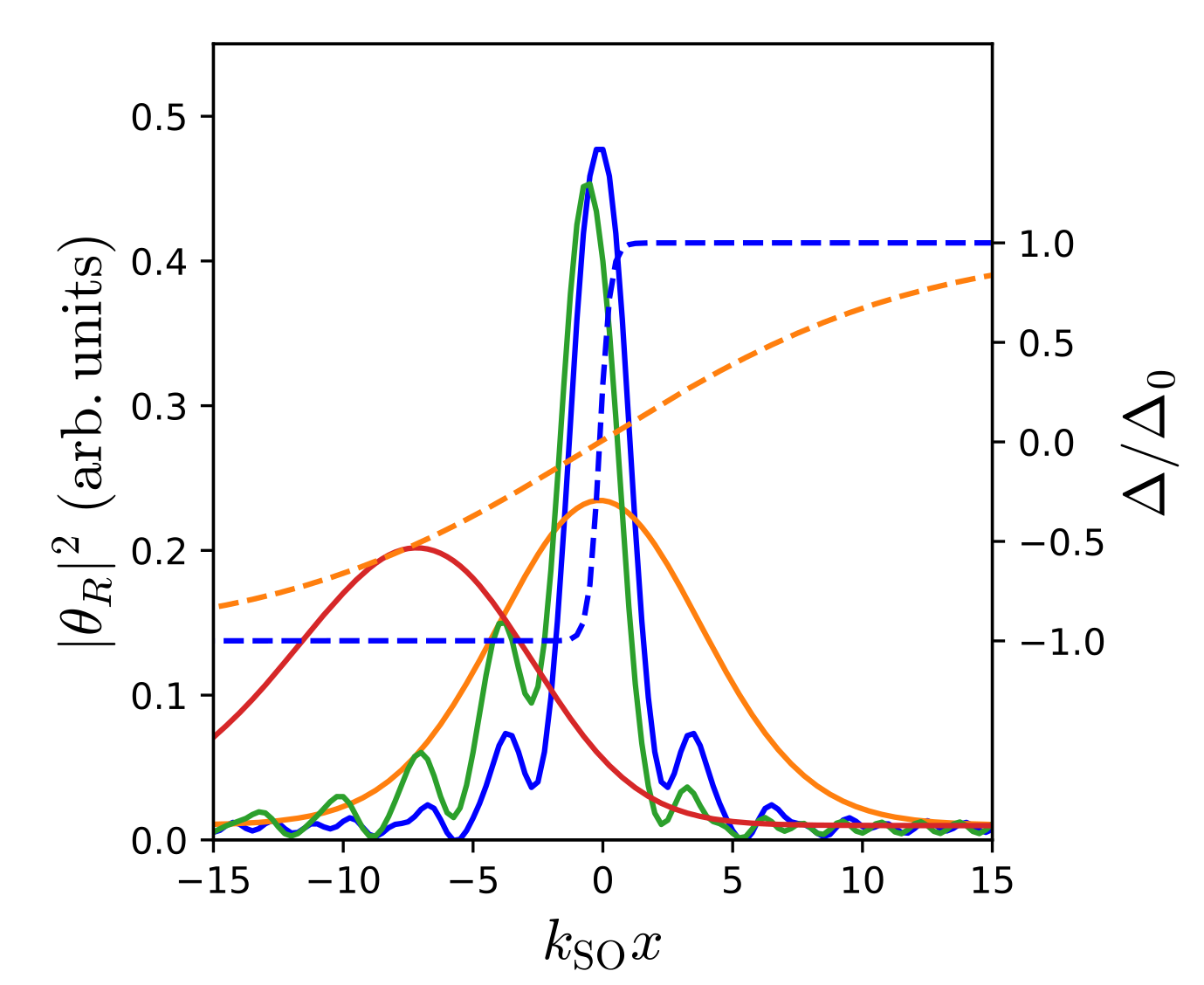}
    \caption{
Probability density $|\theta^\sigma_R(x,k_y)|^2$ for the
flattened band resonant state, $\varepsilon^\sigma_R(k_y)$, 
for narrow and wide DWs. The blue and green solid lines correspond to $k_\text{SO}\zeta=3.3\cdot10^{-2}$ at $k_y=0$
and $k_y=0.18k_\text{SO}$, respectively. The yellow and red solid lines correspond to $k_\text{SO}\zeta=1.3$ at $k_y=0$ and $k_y=0.17k_\text{SO}$, respectively. The blue and yellow dashed lines represent the exchange field profile at $k_\text{SO}\zeta=3.3\cdot10^{-2}$ and $k_\text{SO}\zeta=1.3$, respectively. The ratio of the exchange energy to the
BR-splitting energy is given by $\frac{\Delta_0}{E_\text{SO}}=0.75$.
}
\label{fig:Fig3}
\end{figure}

The above trends of the characteristics of the resonant state $\epsilon_R^{\sigma}(k_y)$
under the DW texture variation can be interpreted on a qualitative level by comparing 
the behavior of the spatial profile of the probability density 
$|\theta_R^{\sigma}(x, k_y)|^2$ for the rigid DW and smooth DW. 
Figure~\ref{fig:Fig3} shows that the
narrow DW creates the state with the relatively wide core component 
$\theta^{(0)}(x, k_y = 0) \sim \exp(-k_0|x|)$ (where $k_0^{-1} \gg \zeta$) and 
the noticeable plane-wave component $\vartheta(x, k_y = 0)$. 
In turn, the greatly expanded DW hosts the state with the Gaussian envelope function
$\theta_R^{\sigma}(x, k_y = 0) \sim \theta^{(0)}(x, k_y = 0) 
\sim \exp\left(-\frac{k_0}{2\zeta}x^2\right)$
localized mainly over a scale $\sim\sqrt{\frac{\zeta}{k_0}}$ much shorter than 
$\zeta$ (or $\sqrt{k_0 \zeta} \gg 1$), while the extended (plane-wave) component 
$\vartheta(x, k_y = 0)$ is barely visible against the core component 
$\theta^{(0)}(x, k_y = 0)$. 
Therefore, under the condition $k_0 \zeta > 1$, electron in the resonant state
experiences effectively a reduced exchange field 
$\Delta^* \sim \sqrt{\frac{\alpha \Delta_0}{\zeta}}$, which is significantly smaller 
compared to the magnitude $\Delta_0$. In such a case, states with larger momenta, 
$k > \sqrt{m^* \Delta^*}$, have little effect on the behavior of the model~(\ref{eq:one}). 
As a consequence, the DW-induced resonant state $\varepsilon_R^{\sigma}(k_y)$ 
is close in properties to an ideal state $\varepsilon_R^{(0)}(k_y)$ protected 
by the chiral symmetry.
Figure~\ref{fig:Fig3} also shows that the probability density profile
$|\theta_R^{\sigma}(x,k_y)|^2$ becomes asymmetric relative to the DW location at
$|x|=0$ when the momentum $k_y$ is finite. Furthermore, it is worth noting that the spin density spatial profile $\mathbf{S}_R(x,k_y)$ of the resonant state $\varepsilon^\sigma_R(k_y)$ differs from the profile $|\theta_R^{\sigma}(x,k_y)|^2$ by a small parameter $\frac{\Delta_0}{E_\textit{SO}}$ at any $|k_y| < k_0$, maintaining polarization primarily along the $\boldsymbol{e}_z$ axis.

Apart from the flattened band state $\varepsilon_R^{\sigma}(k_y)$, 
the variation of the
spatial profile $\Delta(x)$ also affects the 1D trivial states, 
the origin of which is  not related to the chiral symmetry features of 
the model~(\ref{eq:one}). Even under a fairly small
DW widening, as can be seen in Fig.~\ref{fig:Fig1}, 
the bound state $\varepsilon_B(k_y)$ disappears
by fully merging with continuum of the 2D states. The linearly dispersing states 
$\varepsilon_L^{(\pm)}(k_y)$ are well-separated in the momentum 
space (Fig.~\ref{fig:Fig1}). The
broadening $\Gamma_L$ grows with increasing DW width $\zeta$. 
The states $\varepsilon_L^{(\pm)}(k_y)$ are mostly spin polarized along the 
$\mathbf{e}_x$ axis, but the polarization
reverses its sign when passing through the point $k_y \approx 0$ (Fig.~\ref{fig:Fig2}). 
If the DW width exceeds the threshold value $\zeta^*$, 
where $k_\text{SO} \zeta^* \approx 0.5$, 1D massive resonant states with energies
$\varepsilon^{(n)}_\text{VP}(k_y) > 0$ and
$\varepsilon^{(-n)}_\text{VP}(k_y) < 0$,
$n = 1, 2, 3 \ldots N$, appear within the rhombus-like momentum-energy window (in 
addition to the state $\varepsilon_R^{\sigma}(k_y)$), as illustrated 
in Fig.~\ref{fig:Fig1}. Such 
states are commonly referred to as the VP states~\cite{PhysRevB.96.201302}. 
The wider DW, the more number $N$ of the VP states within the window. 
Note that 
$\varepsilon^{(n)}_\text{VP}(k_y) \neq 
\varepsilon^{(-n)}_\text{VP}(k_y)$
due to the quadratic in $\mathbf{k}$ term in Eq.~(\ref{eq:one}). 
The VP states are mostly spin polarized along the 
$\mathbf{e}_x$ axis (Fig.~\ref{fig:Fig2}).
Figures S2, S3 and S4 in Supplemental Material (Ref.~\cite{supp}) display the probability density spatial profiles $|\theta_B(x,k_y)|^2$, $|\theta_L(x,k_y)|^2$ and $|\theta_{\text{VP}}(x,k_y)|^2$ for the states $\varepsilon_B(k_y)$, $\varepsilon^{(\pm)}_L(k_y)$ and $\varepsilon^{(\pm)}_{\text{VP}}(k_y)$, respectively. The spin densities of these states, $\mathbf{S}_B(x,k_y)$, $\mathbf{S}_L^{\pm}(x,k_y)$ and $\mathbf{S}_\text{VP}(x,k_y)$, are polarized primarily in the surface plane (unlike $\mathbf{S}_R(x,k_y)$), and the polarization increases with deviation from the point $k_y=0$.

When the direction of domain magnetization in the system under study is inverted, 
in other words, when $\Delta(x) \to \Delta(-x),$
the spin polarization of the 1D DW-induced states reverses the sign.

Here, we restrict ourselves to consideration of the anti-phase DW in 
order to simplify 
the analysis. On the surface of a crystal having, for example, the three-fold or the
four-fold rotational symmetry in the basic plane, domains with non-collinear in-plane 
magnetization directions are generally adjacent. 
In Ref.~\cite{PhysRevB.104.035411}, having omitted the term
quadratic in momentum in the Hamiltonian, it was explored the situation 
when two domains
with arbitrary magnetization orientations in the $(x, y)$ plane are separated by the
rigid DW. Such a DW was shown to generate the 1D flat-band state that 
is spin polarized
along the $\mathbf{e}_z$ normal. The flat-band with the energy
$\varepsilon^{(0)}(k_y) = 0$
exists within the interval $(k_1, k_2)$, where the projections of the two Dirac cones 
$k_1$ and $k_2$ are determined by the domain magnetization orientations. 
This result can
be generalized to the case of a smooth non-collinear DW, when the magnetic moments 
gradually turn in the transition region over the scale $\zeta$, 
taking into account the 
kinetic energy term $\sim \mathbf{k}^2$. 
The main difference of the energy spectrum of 
the smooth coplanar texture,
$\boldsymbol{\Delta}(x) = \mathbf{e}_x \Delta_x(x) + \mathbf{e}_y \Delta_y(x),$
from that of the rigid coplanar texture is in the appearance of the VP states,
$\varepsilon^{(\pm n)}_\text{VP}(k_y),$
under the stipulation $k_\text{SO} \zeta > 1$. Remarkably, 
a DW with a non-coplanar arrangement of magnetic moments,
$\boldsymbol{\Delta}(x) = 
\mathbf{e}_x \Delta_x(x) + 
\mathbf{e}_y \Delta_y(x) + 
\mathbf{e}_z \Delta_z(x)$,
can be shown to lead to significant changes in the spectrum: 
the energy branch of the 1D resonant state $\varepsilon_R^{\sigma}(k_y)$ shifts 
to the upper or lower (depending on the sign of $\Delta_z(x)$) edge of the local 
exchange gap as the width of the DW increases, while the effective mass $m_R$ is reduced.
The 2D and 1D electronic states obtained and described above are governed by the conventional BR effect. If the higher‑order terms in momentum $k$ around the 2D Brillouin zone center are relatively small, the characteristics of the resonant state $\varepsilon^{\sigma}_R(k_y)$, including its stability, will not change significantly. Otherwise, for example, for cubic BR effect, a separate problem needs to be solved, which is beyond the scope of our approach.

\begin{figure*}
    \centering
    \includegraphics[width=0.8\linewidth]{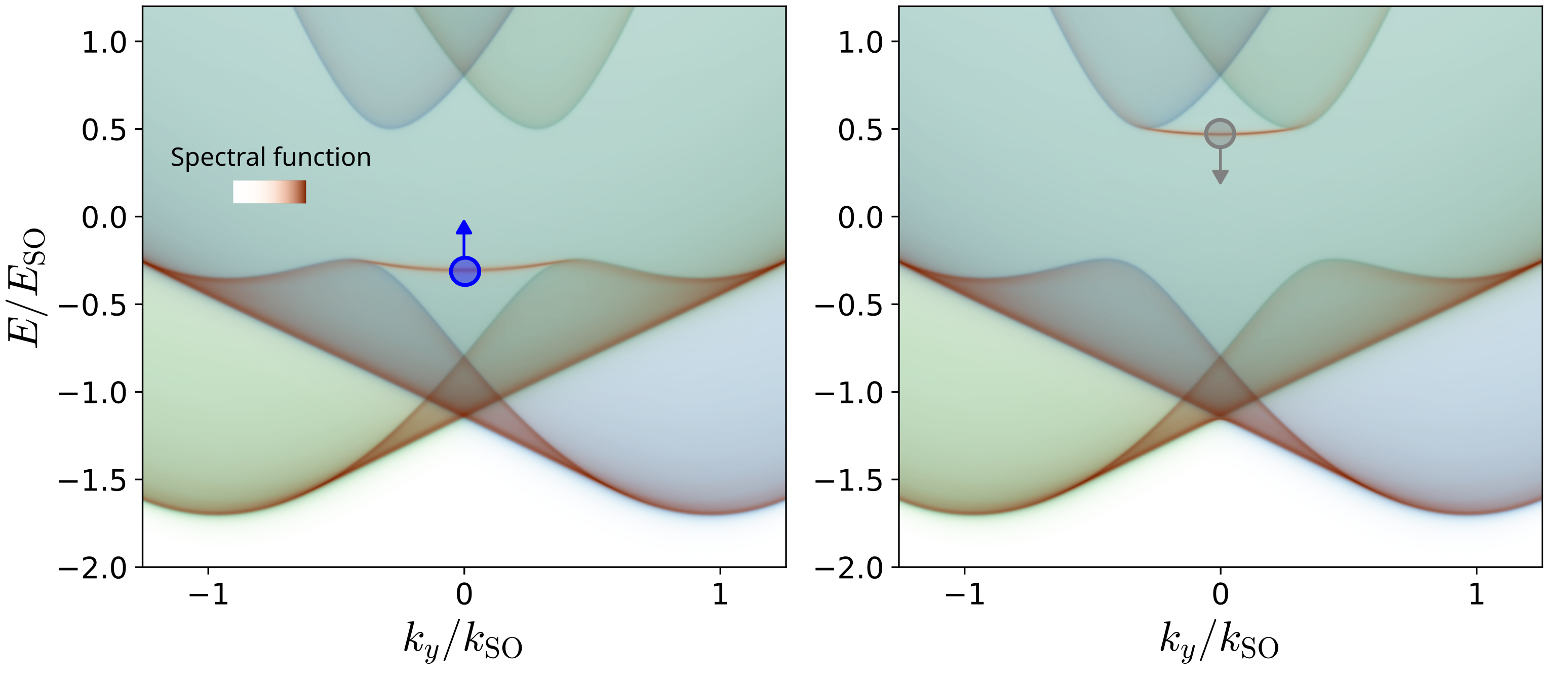}
    \caption{
Spectral structure of electronic states on the surface with the
BR-splitting for multi-domain texture under an applied magnetic field
orthogonal to the surface. The field induces the gap
$2\Delta_z$ in the 2D band spectrum and
modifies the 1D states at DWs. The left and right panels show the
resonant state dispersion $\varepsilon^\sigma_R(k_y)$ in the
case of a ``head-to-head'' DW and a ``tail-to-tail'' DW, respectively.
The arrows indicate the direction of the spin-polarization along the
$\mathbf{e}_z$ axis. The parameters are chosen as
$\frac{\Delta_0}{E_\text{SO}}=0.8$,
$\frac{\Delta_z}{E_\text{SO}}=0.4$ and
$k_\text{SO}\zeta=0.33$. The condition
$\Delta^2_x(\pm \infty)+\Delta_z^2 = \Delta_0^2$ is assumed to 
satisfy away from the boundary between domains.}
    \label{fig:Fig4}
\end{figure*}

\section{SURFACE RESPONSE TO AN EXTERNAL MAGNETIC FIELD}

In a real sample the multiple domains with opposite direction of the magnetic moments
cancel each other, resulting in vanishing net surface magnetization
$\langle \mathbf{M}(x,y) \rangle = 0$.
Also, the spin polarizations of the 1D flattened band states emergent at DWs that are
anti-symmetric with respect to each other, i.e., kink $\Delta(x)$ and anti-kink 
$\Delta(-x)$, are antiparallel and completely mutually compensated,
$\langle \boldsymbol{S}(x,y) \rangle = 0$.
When the sample is subjected to the magnetic field $\mathbf{H} = H_z \mathbf{e}_z$ 
applied normally to the surface plane, the local magnetization 
$\mathbf{M}(x,y)$ leaves the plane acquiring an out-of-plane 
component $M_z \mathbf{e}_z$, which can be considered independent of the coordinate. 
Correspondingly, the exchange gap
$2\Delta_z = 2JM_z$
is opened in the 2D band spectrum at
$k_y = \pm k_\text{SO}$.
The magnetic field $\mathbf{H}$ enters in the Hamiltonian~(\ref{eq:one}) via the exchange energy 
$\Delta_z$, which directly affects the 1D state in such a way that the almost flat 
spin-polarized band is shifted upward in energy in the case of a "head-to-head" DW,
$\varepsilon_R^{\uparrow}(k_y, \mathbf{H}) =
\varepsilon_R^{\uparrow}(k_y, \mathbf{H} = 0) - \Delta_z$,
and, accordingly, downward in the case of a "tail-to-tail" DW,
$\varepsilon_R^{\downarrow}(k_y, \mathbf{H}) = 
\varepsilon_R^{\downarrow}(k_y, \mathbf{H} = 0) - \Delta_z,$
where $|k_y| < k_0$. This result can be straightforwardly obtained in our minimal 
model~(\ref{eq:one}) under the condition that $\Delta_z \ll \Delta_0$. When deviating from this
condition, the resonant states acquire a quasi-parabolic dispersion, as shown in 
Fig.~\ref{fig:Fig4}. Thus, when the external field is switched on, the energy splitting develops in 
the flattened band. Here, for simplicity, we consider the magnetic texture with
antiphase DWs where the distance between DWs $L$ is very large,
$L \gg (\zeta, k_0^{-1}).$
The density of states of the narrow-band weakly dispersive resonant state
$\varepsilon_R^{\sigma}(k_y, \mathbf{H})$
can be approximated by the Lorentzian. With this
assumption, the equilibrium occupancy of this state as a function of 
the chemical potential $\mu$ is given by
\begin{equation}
\rho_R^{\sigma}(\mu) = 
\int_{-\infty}^{\infty} 
\frac{d\omega}{\pi} 
\frac{\Gamma_R^{(0)}}
{(\omega - \overline{\omega}_R^{(0)} + \sigma \Delta_z)^2 + 
	[\Gamma_R^{(0)}]^2} 
f(\omega, \mu),
\end{equation}
where the superscript $\sigma = -$ ($\sigma = +$) is for the spin 
polarization up $\uparrow$ (down $\downarrow$), the energy 
$\overline{\omega}_R^{(0)}$ is a 
gravity center of the flattened band $\varepsilon_R^{\sigma}(k_y)$, 
$f(\omega, \mu) = \left[ 1 + \exp\left(\frac{\omega - \mu}{k_B T}\right)\right]^{-1}$ 
is the Fermi-Dirac function. At zero temperature $T = 0$, the net spin 
polarization associated with the 1D resonant states is proportional to

\begin{widetext}
\begin{equation}   
\frac{\rho_R^{\uparrow}(\mu) - \rho_R^{\downarrow}(\mu)}{2} = 
\frac{1}{2\pi} \Big[ 
\arctan\left(\frac{\mu - \overline\omega_R^{(0)} + \Delta_z}{\Gamma_R^{(0)}}\right) - 
\arctan\left(\frac{\mu - \overline\omega_R^{(0)} - \Delta_z}{\Gamma_R^{(0)}}\right)
\Big].
\label{eq:four}
\end{equation}
\end{widetext}

This is the average amount of the spin polarization carried by one of the DWs 
on the surface. By means of electrostatic gating the chemical potential can be
tuned within the window in the projection of the 2D surface states 
from $-\Delta_0$ to $\Delta_0$. In the case of 
$\Gamma_R^{(0)} < \Delta_z$, upon increasing $\mu$, the 
polarization~(\ref{eq:four})  begins to rise and goes out onto 
the plateau reaching a value about 
$1/2$ within the region $|\mu - \overline{\omega}_R^{(0)} | < \Delta_z$, upon 
further increasing $\mu$, the polarization decreases. 
In the case of $\Delta_z \to 0$, we arrive at the spin susceptibility
\begin{widetext}
\begin{equation}
\chi_z^{(S)}(\mu) \sim 
\frac{\cal N}{2} \frac{d}{dH_z} 
\left[\rho_R^{\uparrow}(\mu) - \rho_R^{\downarrow}(\mu)\right] = 
\frac{J\cal N}{\pi} 
\frac{\Gamma_R^{(0)}}
{(\mu - \overline\omega_R^{(0)})^2 + 
[\Gamma_R^{(0)}]^2} \chi_z^{(M)},
\label{eq:five}
\end{equation}
\end{widetext}
where $\chi_z^{(M)} = \frac{dM_z}{dH_z}$ is the transverse susceptibility of 
the magnetic moments ordered within the large domains, $\cal N$ is a surface 
density of DWs. Note that the spin polarization can be oriented either 
along or against the external field, depending on the sign of $J$.

\begin{figure}
    \centering
    \includegraphics[width=\linewidth]{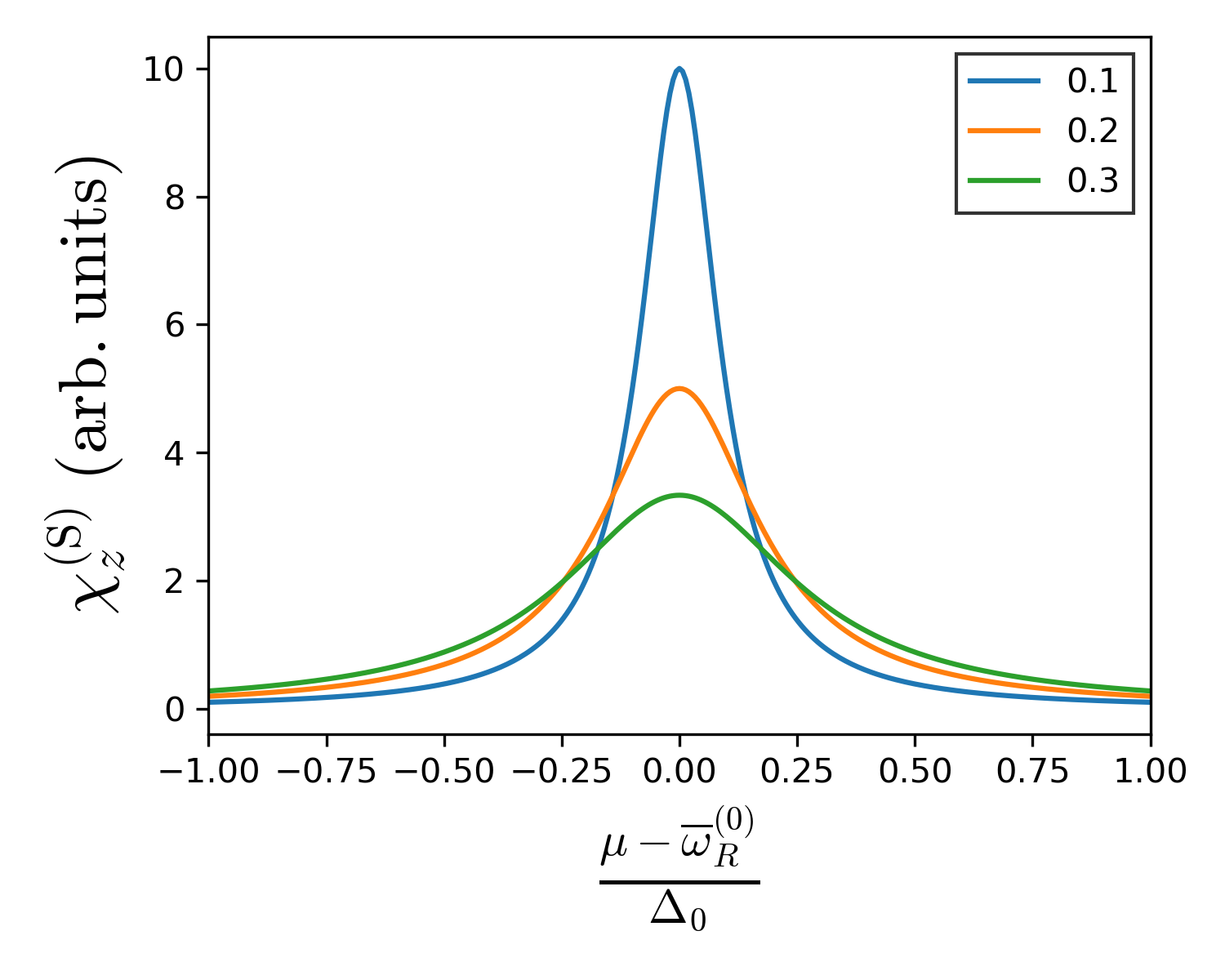}
    \caption{
    Spin susceptibility $\chi^{(S)}_z(\mu)$ as a function of the chemical potential at different values of the spectral broadening,
 $\frac{\Gamma^{(0)}_R}{\Delta_0}=0.1$ (blue line), 0.2 (yellow line) and 0.3 (green line).\label{fig:Fig5}}
\end{figure}

It turns out that the surface exhibits a significant enhancement of the 
susceptibility when the chemical potential passes through the resonant 
state position. This effect is
attributed to the large density of state of the flattened band 
$\varepsilon_R^{\sigma} (k_y)$, which is expressed through parametrical 
dependence on $\Gamma_R^{(0)}$. On the other hand, as shown above, 
the resonance width $\Gamma_R^{(0)}$ is very sensitive to the DW configuration 
defined by $\zeta$. It should be expected that a surface with wider DWs 
will show the response $\chi_z^{(S)} (\mu)$ with a narrower peak.
The behavior of the spin susceptibility is illustrated in Fig.~\ref{fig:Fig5}.


The distinctive features of the behavior of the surface polarization~(\ref{eq:four}) and enhanced susceptibility~(\ref{eq:five}) can be recorded in magneto-optical measurements under the conditions that the disorder broadening and thermal energy $k_B T$ are below the spectral broadening $\Gamma_R^{(0)}$ and, at the same time, the exchange energy value $\Delta_0$ is small as compared with the BR-splitting $E_\text{SO}$. Under the above conditions, as well as if the density $\mathcal{N}$ is high enough, one can extract the DW contribution $\chi_z^{(S)}$ from the total signal,
$\chi_z = \chi_z^{(M)} + \chi_z^{(S)} + \chi_z^{(2D)}$,
because it is approximately one or two orders of magnitude larger than the magnetic susceptibility of the domain local moments $\chi_z^{(M)}$ and a spin susceptibility of the 2D states $\chi_z^{(2D)}$. The spin polarization~(\ref{eq:four}) can be expected to exceed the magnetization $M_z$ when the amplitude of the external field $H_z$ is lower than the typical value of the spin-flip transition field $H_f \sim 1$~T.

At a relatively large external field, $H_z > H_f$, when the domain magnetization deviates from the basal plane, and the gap $2\Delta_z$ of the order of $2\Delta_0$ opens up, the spectrum of the 1D resonant state $\varepsilon^{\sigma}_R(k_y, \mathbf{H})$
undergoes significant changes, as is evident from Fig.~\ref{fig:Fig5}. Nevertheless, even in this case, spin polarization can be roughly approximated by using Eq.~(\ref{eq:four}). However, the following points should be kept in mind. Firstly, as $H_z$ increases,  the DW concentration $N$ decreases. Secondly, under the natural assumption that the amplitude of magnetization in the domains is fixed, $\Delta^2_x(\pm \infty) + \Delta_z^2 = \Delta_0^2$, the range of existence of the flattened band state, $|k_y| < k_0$, narrows with the growing field $H_z$. Accordingly, the peak in the density of states decreases, and consequently, the response of the multi-domain surface to the external field diminishes. When the magnetization in the domains is saturated, $\Delta_z=\Delta_0$, the state $\varepsilon^{\sigma}_R(k_y,\mathbf{H})$ disappears. Thirdly, the spin polarization (\ref{eq:four}) becomes less noticeable against the background of the domain magnetization
$M_z \sim H_z$.

The imperfections of the real surface (such as impurities, surface roughness and other defects) can impact on the phenomena under consideration. To assess their contribution, we consider for simplicity the model of disorder created by randomly located scatterers with a weak short-range potential, $V(\mathbf{r}) = \sum_i V_i \delta(\mathbf{r}-\mathbf{R}_i)$, $\mathbf{r}=(x,y)$,
which is treated in the Born approximation. The corresponding quasi-particle self-energy correction $\Gamma_\text{dis} \sim n \langle V_i^2 \rangle$ appears in addition to the resonance broadening $\Gamma_R^{(0)}$, where $n$ is the defect concentration. Thus, substituting $\Gamma^{(0)}_R \to \Gamma^{(0)}_R + \Gamma_{\text{dis}}$ in Eqs.~(\ref{eq:two})-(\ref{eq:five}), one can phenomenologically estimate how the stability of the flattened band resonant state and the response of a multi-domain surface to the external field will change depending on the level of surface imperfection (under deviation from ideal circumstances).

\section{DISCUSSION}

The BR-splitting of the 2D states at both the Si- and Gd-terminated 
surfaces of the AFM 
GdIr$_2$Si$_2$, residing in a large projected gap around the $\overline{\text{M}}$ 
point, as well as an impact of the in-plane exchange field on these states have been 
theoretically described and surely observed through angle-resolved photoemission 
spectroscopy (ARPES)~\cite{PhysRevB.103.035123}. 
The 2D states with similar spectral 
features are discovered 
in the valence-fluctuating material EuIr$_2$Si$_2$, where despite of its non-magnetic 
bulk, the Si-terminated surface exhibits easy-plane 2D ferromagnetism~\cite{Schulz2019}. 
These measurements showed the significant spin splitting and asymmetry of the 2D band dispersion along momentum perpendicular to the magnetization direction. According to the authors, this is a consequence of the SOC and structure inversion asymmetry in combination with the in-plane exchange field provided by the ferromagnetically ordered 4{\it{f}}-moments in the near-surface Eu or Gd layers. The presence of magnetic domains at the surface, which are characterized by a different in-plane orientation of the Eu or Gd magnetic moments (related to the four-fold rotational symmetry of the crystal) was emphasized in Refs.~\cite{Schulz2019, PhysRevB.103.035123}.
Unfortunately, the question of the surface states is still open for the 
EuA$_2$X$_2$ and EuTX compounds having an intrinsic AFM order and requires special 
ARPES study
and the complementary simulations in the frame of density functional theory. If the
existence of the surface states combining spin-orbit and exchange splitting is
reliably established, a quite challenging issue is how the predicted 1D resonant
states could be found experimentally.

It is necessary to identify the source of the predicted 1D resonant states at the material
surface. The presence of magnetic domains with different polarization in accordance
with four-fold anisotropy at the Si surface was checked for both EuIr$_2$Si$_2$ and GdIr$_2$Si$_2$~\cite{Schulz2019, PhysRevB.103.035123}. 
However, it should be noted that the domain structure can stem from an
inevitable surface roughness. For instance, in the case of GdIr$_2$Si$_2$, where
ferromagnetically ordered rare-earth-atom monolayers are stacked
antiferromagnetically along the growth axis, every surface step of the Si-Ir-Si-Gd
block height (on the cleaved single crystal surface) causes a boundary between
terraces with opposite magnetization directions, 
even as the bulk is in a single-domain
magnetic phase. Such steps may be associated with atomically sharp anti-phase
magnetic boundaries. However, it should be noted the following. The 2D BR state
penetrates into the bulk to a depth of the order of the Si-Ir-Si-Gd block~\cite{PhysRevB.103.035123}. Hence,
the electron quasiparticle moving along the GdIr$_2$Si$_2$ 
surface feels more the change
of the crystal potential than the altering of the exchange field at the step. In our
approach, the driving force for the emergent 1D resonant states is a conventional DW
which is nucleated in the magnetic bulk and terminated at the sample surface or is
present on the FM surface over the paramagnetic bulk~\cite{Hubert_book}. 
Sass and coauthors~\cite{Sass_2020, PhysRevLett.125.037201}
have directly observed magnetic domains in an intrinsic AFM topological
insulator MnBi$_2$Te$_4$ using magnetic force microscopy. In Ref.~\cite{ma18235337} the AFM domains
and DWs in MnBi$_2$Te$_4$ have been successfully visualized via a direct-space and
real-time coherent X-ray imaging technique. These techniques can also enable
experimentalists to expand the search for the DWs to broader classes of AFM
compounds, as well as to other magnetic materials.

With the knowledge of the position, size and texture of the inter-domain boundary one
can try to catch the 1D surface electronic states caused by it. To directly measure
them it seems obvious rely on spin-polarized scanning tunneling microscopy and
spectroscopy (STM/STS) across DW~\cite{Bode2006}. Local scanning probe experiments with STM/STS
could uncover a significant peak of the local density of states near DW,
which originates from the resonant state singularity attributed to the flattened band
$\varepsilon_R^{\sigma}(k_y).$
This peak is localized over the core length of
$\left| \theta_R^{\sigma}(x, k_y) \right|^2,$
which is varied from
$\sim k_0^{-1}$ at $k_0 \zeta \ll 1 $ to 
$\sim\sqrt{\frac{\zeta}{k_0}}$ at 
$\sqrt{k_0 \zeta} \gg 1$.
We can get an estimate
$k_0^{-1} \approx 10$~nm
using the characteristic values of the model parameters
$\alpha \approx 1$~eV$\cdot$A and
$\Delta_0 \approx 10$~meV.
Thus, our approach works well for realistic situations where the magnetization around
DW changes smoothly over long distance $\zeta$ that can range from a few nm to tens
and hundreds of nm. In turn, the contributions to the local density of states
associated with other 1D states generated by DW would be less noticeable in STS. 
It should also be noted that the 1D resonant state $\varepsilon^\sigma_R(k_y,\mathbf{H})$ 
is highly sensitive to an external magnetic field. In the field perpendicular to the surface plane the energy position of the resonant state shifts together with the edge of the local gap
($\Delta_z$ or $-\Delta_z$ depending on the direction of the vector $\mathbf{H}=H_z\mathbf{e}_z$) in the spectrum of the 2D states. With increasing strength $H_z$ the peak in the density of states decreases and then disappears when the out-of-plane magnetization is saturated. Such a behavior can be straightforwardly observed in real-space STS imaging. A specific response of the 1D flattened band state caused by DW to the external field distinguishes it from other states simultaneously present at the surface, for example, from a state induced at the step. 
A
direct visualization of the 1D states is typically hindered either by 
disorder at the
physical inter-domain boundaries or by insufficient spatial resolution on nm scale.

In principle, signs of the existence of 1D states in multi-domain regime 
can be tracked indirectly in electrical transport measurements. 
The electrons occupying dispersion branches
$\varepsilon_\text{VP}^{(\pm n)}(k_y)$, 
$\varepsilon_B(k_y)$, 
$\varepsilon_L^{(\pm)}(k_y)$
and propagating through the 1D channels along DWs can partially increase 
the surface conductivity. However, such an effect is 
difficult to pick against the 2D BR-states and in the presence of other 
defects on the surface. On the other hand, the 1D channels hosting heavy 
fermions suppress the surface transport when the chemical potential $\mu$ 
crosses the resonant energy
$\varepsilon_R^{\sigma}(k_y)$.
It is worth recalling the work~\cite{Checkelsky2012}, where the transport response of 
the surface states on cleaved single crystals of Mn-doped Bi$_2$(Te,Se)$_3$
TI has been explored. The authors have observed an enhanced conductivity in 
the vicinity of the magnetization reversal as the chemical potential was 
tuned inside the exchange gap. They have explained this anomalous behaviour 
at low carrier concentration in terms of in-gap chiral conducting states 
trapped by DWs separating the regions with opposite out-of-plane direction 
of the Mn magnetic moments. Recently, we have argued that the chiral 
resonant states with quasi-linear dispersion, which is associated with 
the boundary between domains with opposite magnetization perpendicular 
to the surface, can make a significant contribution to intrinsic transverse conductivity when the BR splitting
exceeds the exchange one~\cite{Menshov2025}. In the present investigation, in
Section III, we show that the 1D resonant states govern the surface
response to an external magnetic field as the chemical potential
approaches the energy position of the band
$\varepsilon_R^{\sigma}(k_y)$. That is consistent with high
density of states of the 1D resonant states carried by DWs which delimit
the domains with opposite in-plane magnetization at the surface with
strong BR-splitting. Incidentally, the chemical potential positioning at
the resonant state with high precision can be made easier due to its
pining to the flattened band with the large density of states. The
drastic enhancement of the spin susceptibility is the macroscopic
manifestation of the nontrivial Berry curvature of the 2D electron
states in the momentum space of the easy-plane magnetic materials
compared to their counterparts with an uniaxial anisotropy displaying
the transport peculiarities. Therefore, we propose to verify the
existence of the resonant states at DWs in a relatively simple and
reliable way by magnetic measurements at the surfaces of the cleaved
single crystals of the EuA$_2$X$_2$ or EuTX
compounds. The corresponding experiments in devices, where both the
domain structure and the chemical potential position can be controlled,
would allow one to test our results.

\section{CONCLUSION}

In the present theoretical study, the detailed classification of the 1D
states induced by the boundary between domains with the in-plane
magnetization at the surface of materials with strong SOC was carried
out. We have explored how the DW width influences the appearance and
properties of these states. The DW is clarified to always host the 1D
almost dispersionless and out-of-plane spin-polarized resonant state
which is caused by chiral symmetry of the system at small momenta.
Remarkably, this state becomes more stable as the DW width increases.
The physical consequences of the phenomena connected with the resonant
states and how they should be observed experimentally are discussed. In
particular, our results reveal drastically enhanced out-of-plane spin
susceptibility of the surface in the multi-domain phase that is
attributed to strong density of state of the flattened band of the 1D
resonant state. This is a phenomenon inherent to magnetic materials with
BR-splitting. However, further experimental verification is needed. Our
findings advance the understanding of the interplay between topology and
magnetism in quantum materials. The predicted effects may be important
for spintronic applications as well as designing sensors for detecting
extremely weak magnetic fields.

\section*{ACKNOWLEDGMENT}

We acknowledge the support of the St. Petersburg State University,
project no. 125022702939-2.

\section*{REFERENCES}
\bibliography{biblio.bib}

\end{document}